\documentclass[showpacs,prd,superscriptaddress,onecolumn]{revtex4}

\usepackage{amsmath}
\usepackage{amssymb}
\usepackage{amsfonts}
\usepackage{graphicx,bm}
\usepackage{dcolumn}
\usepackage[colorlinks=true]{hyperref}
\usepackage{color,amsxtra}
\usepackage{epsf}
\usepackage{enumerate}
\usepackage{hhline}
\usepackage{array}
\usepackage{tabularx}

\newcommand{\be}{\begin{equation}}
\newcommand{\ee}{\end{equation}}
\newcommand{\bea}{\begin{eqnarray}}
\newcommand{\eea}{\end{eqnarray}}
\newcommand{\beaa}{\begin{eqnarray*}}
\newcommand{\eeaa}{\end{eqnarray*}}

\begin{document}

\tolerance=5000

\title{DESI Observationally Compatible String-inspired Gravity}
\author{S.D. Odintsov}
\email{odintsov@ice.csic.es} \affiliation{Institut de Ci\`{e}ncies de l'Espai,
ICE/CSIC-IEEC, Campus UAB, Carrer de Can Magrans s/n, 08193 Bellaterra (Barcelona),
Spain}
 \affiliation{Instituci\'o Catalana de Recerca i Estudis Avan\c{c}ats (ICREA),
Passeig Luis Companys, 23, 08010 Barcelona, Spain}
\author{V.K. Oikonomou}
\email{v.k.oikonomou1979@gmail.com;voikonomou@gapps.auth.gr}
\affiliation{Department of Physics, Aristotle University of
Thessaloniki, Thessaloniki 54124, Greece}
\affiliation{Center for
Theoretical Physics, Khazar University, 41 Mehseti Str., Baku,
AZ-1096, Azerbaijan}
\author{G.S. Sharov}
 \email{sharov.gs@tversu.ru}
 \affiliation{Tver state university, Sadovyj per. 35, 170002 Tver, Russia}

\begin{abstract}
Several viable inflationary string-inspired Gauss-Bonnet gravity
models with adiabatic inflationary perturbations are considered
with regard to their dark energy predictions. These models are
viable during the inflationary regime and are compatible with the
current observations of the Cosmic Microwave Background radiation
and the GW170817 event. Moreover, for the class of models we
consider, the inflationary perturbations are adiabatic. We
consider six distinct scenarios, in which the scalar field
coupling function is connected with the scalar potential. We study
the late-time evolution of these models and test them with the
latest observational data including the Pantheon+ catalogue with
Type Ia supernovae, the Dark Energy Spectroscopic Instrument
measurements of baryon acoustic oscillations, the Hubble parameter
estimations and data from cosmic microwave background radiation.
Six considered EGB models can satisfy the mentioned observational
limitations, if during their late-time evolution the scalar field
$\phi$ and the potential $V(\phi)$ are approximated by constant
values. Under these conditions, the considered EGB models yield
very similar predictions and appear to be more successful than the
$\Lambda$ Cold Dark Matter model in $\chi^2$ statistics and with
Akaike information criterion. Finally, the Einstein-Gauss-Bonnet
models we consider here yield a larger value for the Hubble rate
at present day, partially addressing the $H_0$-tension problem at
$1\sigma$.
\end{abstract}

\maketitle
%

\section{Introduction}

A significant progress in cosmology during the last decades has
been achieved on the base of new observation data and new
theoretical ideas. However, the number of problems and open
questions in this branch of science does not diminish, but grows.
The major problems are mainly related with the unexplained nature
and properties of dark energy and dark matter, two unidentified
components, dominating in the Universe now and over the late-time
cosmological epoch. It is unclear, can the most popular
$\Lambda$-Cold-Dark-Matter model ($\Lambda$CDM) explain all recent
observational data, or some modifications are required in the
context, or even beyond General Relativity (GR), for reviews, see
\cite{Bamba:2012cp,Huterer:2017buf,Nojiri:2017ncd,Capozziello:2011et}.
On the other hand, the search for inflation is still ongoing, and
in the next years some new insights are going to be given by the
next generation Cosmic Microwave Background (CMB) radiation
experiments.

Among sharp problems in modern cosmology one can mention the
Hubble tension between $\Lambda$CDM-based Planck  estimations
\cite{Planck2018}  of the Hubble constant, and measurements by
SH0ES group \cite{Riess:2024vfa,CosmoVerseNetwork:2025alb}. The
latest Baryon Acoustic Oscillations (BAO) data measured by Dark
Energy Spectroscopic Instrument (DESI)  \cite{DESI:2025zgx}
contradicts the $\Lambda$CDM model in favor of  dynamical dark
energy. The tensions between observations and the $\Lambda$CDM
have generated an important stream of works
\cite{DiValentino:2020naf,Dai:2020rfo,He:2020zns,Nakai:2020oit,Agrawal:2019dlm,Yang:2018euj,
Ye:2020btb,Vagnozzi:2021tjv,Desmond:2019ygn,Hogas:2023pjz,OColgain:2018czj,Vagnozzi:2019ezj,
Krishnan:2020obg,Colgain:2019joh,Vagnozzi:2021gjh,Lee:2022cyh,Krishnan:2021dyb,Ye:2021iwa,Ye:2022afu,Verde:2019ivm,Menci:2024rbq,Adil:2023ara,Reeves:2022aoi,Ferlito:2022mok,
Vagnozzi:2021quy,DiValentino:2020evt,DiValentino:2019ffd,DiValentino:2025sru,Valletta:2025bgu,Montani:2025nmz,Fazzari:2025mww,Montani:2025jkk,Schiavone:2024heb,Montani:2024pou,Montani:2024ntj,Escamilla:2024xmz,Montani:2023ywn,Montani:2023xpd,Nojiri:2026gfw,Nojiri:2025uew,Adhikary:2025khr,Odintsov:2024woi}.

Open questions concerning dark energy motivate cosmologists to
suggest new ideas and models, in particular, in the direction of
modified gravity theories beyond GR
\cite{Bamba:2012cp,Huterer:2017buf,Nojiri:2017ncd}. One of the
most promising scenarios among these theories, include models
containing the Gauss-Bonnet (GB) invariant. Such models emerge as
ultraviolet corrections of the minimal coupled scalar field theory
\cite{Codello:2015mba}, quadratic GB terms appear in low energy
effective action of string theory \cite{Wheeler:1986}.

The  GB term  in the gravitational action is a topological
invariant in four dimensions, so any linear term in the action
turns out a total derivative and does not modify dynamical
equations. There are several approaches to include the GB term in
a gravitational action: (a) to add extra spatial dimensions
\cite{ElizaldeMOOF:2007,PavluchenkoT:2009,ChirkovGT:2021}; (b) to
consider theories with non-trivial Lagrangians (modified GB
gravities)
\cite{Nojiri:2005jg,CognolaENOZ:2006,BambaOSZ:2010,NojiriOTT:2010,ElizaldeMOS:2010,Cruz-DombrizS:2012,BenettiSCAL:2018,LeeT:2020,NavoE:2020,OdintsovOFF:2020,DeLaurentis:2015fea,Oikonomou:2017,NojiriOOP:2021}
and (c) to include scalar fields coupled to the GB term
 \cite{Kawai:1998ab,AlexeyevTU:2000,Nojiri:2005vv,Nojiri:2006je,Cognola:2006,Bamba:2014zoa,NojiriOP:2022,
Guo:2009uk,Guo:2010jr,Jiang:2013gza,KohLLT:2014,Yi:2018gse,Odintsov:2018zhw,NojiriOOCP:2019,Odintsov:2020mkz,OikonomouF:2020nm,Fomin:2020,Pozdeeva:2020,PozdeevaGSTV:2020,
Odintsov:2019clh,Oikonomou:2025ccs,Odintsov:2020sqy,Odintsov:2020zkl,Odintsov:2020xji,Oikonomou:2020oil,OdintsovOF:2021,Odintsov:2023aaw,Elizalde:2023rds,
Odintsov:2022zrj,OdintsovOS:2025kyw,Oikonomou:2024etl,OdintsovO:2026veu}.

Among the last class of GB theories, with the GB term
non-minimally coupled to a scalar field, one can extract a
subclass, where Lagrangian depends linearly on the Ricci scalar
and on the GB term. These gravity scenarios are called
Einstein-Gauss-Bonnet (EGB) theories or scalar EGB theories
\cite{Nojiri:2005vv,Nojiri:2006je,Cognola:2006,Bamba:2014zoa,NojiriOP:2022,Guo:2009uk,Guo:2010jr,Jiang:2013gza,KohLLT:2014,
Yi:2018gse,Odintsov:2018zhw,NojiriOOCP:2019,Odintsov:2020mkz,OikonomouF:2020nm,Fomin:2020,Pozdeeva:2020,PozdeevaGSTV:2020,Odintsov:2019clh,
Oikonomou:2025ccs,Odintsov:2020sqy,Odintsov:2020zkl,Odintsov:2020xji,Oikonomou:2020oil,OdintsovOF:2021,Odintsov:2023aaw,Elizalde:2023rds,
Odintsov:2022zrj,OdintsovOS:2025kyw,Oikonomou:2024etl,OdintsovO:2026veu}.
These models were applied to describe both the early and late-time
era. In particular, in scalar EGB gravities numerous inflationary
scenarios were developed and explored
\cite{Guo:2009uk,Guo:2010jr,Jiang:2013gza,KohLLT:2014,Yi:2018gse,Odintsov:2018zhw,NojiriOOCP:2019,Odintsov:2019clh,Odintsov:2020sqy,
Odintsov:2020zkl,Odintsov:2020xji,Oikonomou:2020oil,Odintsov:2020mkz,OikonomouF:2020nm,Fomin:2020,Pozdeeva:2020,PozdeevaGSTV:2020,Oikonomou:2025ccs}.

Considering  scenarios with  the GB term one should remember, that
in EGB theories, the speed of gravitational waves (GW) differs
from the speed of light. Hence, for viable models this difference
should be very small for successful describing the GW170817 event
observed by the LIGO/VIRGO collaboration
\cite{LIGOScientific:2017vwq,Ezquiaga:2017ekz} in the framework of
a GB model. In EGB scenarios, this constraint can be satisfied if
the coupling function $\xi$ between the scalar field and the GB
term is restricted by the equation \cite{HwangN:2005}
$\ddot\xi=H\dot\xi$, where $H$ is the Hubble parameter. This
approach was developed in papers
\cite{Odintsov:2020sqy,Odintsov:2020zkl,Odintsov:2020xji,Oikonomou:2020oil,OdintsovOF:2021,Odintsov:2023aaw,Elizalde:2023rds,Odintsov:2022zrj,OdintsovOS:2025kyw},
where some viable EGB scenarios were suggested and tested.

In this paper we consider an alternative approach
\cite{Oikonomou:2024etl,OdintsovO:2026veu} assuming that the
GW170817 constraint \cite{LIGOScientific:2017vwq} may be satisfied
beyond the mentioned restriction $\ddot\xi=H\dot\xi$. In
particular, in Ref. \cite{Oikonomou:2024etl} several unrestricted
EGB models are suggested, where the coupling function $\xi$ is
related with the potential with the two being the inverse of each
other. These models were further analyzed in
\cite{OdintsovO:2026veu} and they were found to produce adiabatic
perturbations. We test a late-time evolution of these EGB models
with the observational data including Pantheon+ catalogue
\cite{PantheonP:2022} of Type Ia supernova (SNe Ia), the DESI data
\cite{DESI:2025zgx} of BAOs, measurements of the Hubble parameter
$H(z)$ (Cosmic Chronometers) and observable parameters of CMB
\cite{Planck2018}.

This work is organized as follows: in section \ref{Models} we
review the dynamics of EGB gravity and introduce the scenarios
explored in the paper. In sect.~\ref{Data}, the observational data
including SNe Ia, BAO, $H(z)$,CMB data and the corresponding
$\chi^2$ functions are described. Sect.~\ref{Results} is devoted
to the results, the best fits of model parameters and viability of
the considered EGB scenarios in comparison to $\Lambda$CDM model.
In section \ref{Con} the main conclusions of the paper are drawn.

\section{Einstein-Gauss-Bonnet gravities}
\label{Models}

In this paper, we briefly recall the EGB models which will be
studied in the present work.  The EGB action in the presence of
perfect matter fluids is,
\begin{equation}
 \label{action}
S=\int{d^4x\sqrt{-g}\left(\frac{R}{2\kappa^2}-\frac{1}{2}g^{\mu\nu}\partial_\mu\phi\partial_\nu\phi-V(\phi)-\frac12\xi(\phi)\,
 \mathcal{G}+\mathcal{L}_\mathrm{matter}\right)}\ .
\end{equation}
Here $\kappa^2=8\pi G$, $\phi$ is a scalar field, $R$ is the Ricci scalar and
$\mathcal{G}=R^2-4R_{\mu\nu}R^{\mu\nu}+R_{\mu\nu\sigma\rho}R^{\mu\nu\sigma\rho}$ is the
Gauss-Bonnet topological invariant. Here $R_{\mu\nu}$ and $R_{\mu\nu\sigma\rho}$ denote
the Ricci tensor and the Riemann curvature tensor respectively. In a flat
Friedman-Lema\^{i}tre-Robertson-Walker (FLRW) metric
 \begin{equation}
\label{metric} ds^2=-dt^2+a(t)^2\delta_{ij}dx^idx^j\
 \end{equation}
with the scale factor $a(t)$ the Ricci scalar and the Gauss-Bonnet term take the form:
 \begin{equation}
 \label{RG}
  R=6(2H^2+\dot H),\qquad \mathcal{G}=24H^2(H^2+\dot H)\ .
 \end{equation}
Hereafter  the ``dot'' denotes $\frac d{dt}$, $H=\dot a/a$.

By varying the action (\ref{action}) with respect to $g^{\mu\nu}$
and $\phi$ we obtain  the FLRW equations:
\begin{eqnarray}
3H^2&=&\kappa^2\bigg(\rho+\frac{1}{2}\dot\phi^2+V+12\dot\xi H^3\bigg)\, ,
\label{eq1} \\
-2\dot H&=&\kappa^2\Big(\rho+P+\dot\phi^2-8\dot\xi H\dot H-4H^2(\ddot\xi-\dot\xi
H)\Big)\, ,
\label{eq2}\\
\ddot\phi&+&3H\dot\phi+V'(\phi)+\frac12\xi'(\phi)\,\mathcal{G}=0\, . \label{eqphi}
\end{eqnarray}
Here the energy density $\rho$ and  pressure $P$ are,
\begin{equation}\label{rhoP}
\rho=\rho_m +\rho_r\,,\qquad
 P=P_r\,
\end{equation}
 and include contributions $\rho_m$, $P_m=0$ from  the cold dark matter and $\rho_r$, $P_r$ from radiation. Each matter component satisfies the continuity
 equation,
 \begin{equation}
 \dot\rho_i+3H(\rho_i+P_i)=0\,,
 \label{cont}
 \end{equation}
hence, the energy density $\rho$ evolute as follows,
\cite{Odintsov:2022zrj,OdintsovOS:2025kyw}:
\begin{equation}
\rho=\rho_m^0a^{-3}+\rho_r^0a^{-4}=\rho_{m}^0\left(a^{-3}+X_ra^{-4}\right),\qquad
X_r=\frac{\rho_r^0}{\rho_m^0}=2.9656\times 10^{-4}.
 \label{rhoXr}\end{equation}
Here the index $0$ denotes present day values at $t=t_0$ and
$a(t_0)=1$.

Any viable EGB scenario should satisfy the restriction on the
speed $c_{GW}\equiv c_T$ of gravitational waves (tensor-type
perturbations) in comparison with the speed of light in natural
units $c=1$,
 \begin{equation}
\big|c_T^2-1\big|<6\cdot10^{-15} ,
 \label{GW17}  \end{equation}
coming from the observations of the GW170817 event
\cite{LIGOScientific:2017vwq,Ezquiaga:2017ekz}. In EGB theories the speed $c_T$  depends
on $\xi(t)$ as follows \cite{HwangN:2005}:
 \begin{equation}
c_T^2=1-\frac{Q_f}{2Q_t}=1-\frac{4(\ddot\xi-H\dot\xi)}{\kappa^{-2}-4H\dot\xi}.
 \label{cGW}  \end{equation}
In particular, the GW170817 restriction (\ref{GW17}) will be fulfilled if $\xi$
satisfies the following differential equation:
 \begin{equation}
 \ddot\xi=H\dot\xi\, .
 \label{ddxi}  \end{equation}
Some EGB scenarios
\cite{Odintsov:2020xji,Oikonomou:2020oil,OdintsovOF:2021,Odintsov:2023aaw,Elizalde:2023rds,Odintsov:2022zrj,OdintsovOS:2025kyw}were
explored and tested under the constraint (\ref{ddxi}).

An alternative approach beyond the constraint (\ref{ddxi}) was
suggested in papers \cite{Oikonomou:2024etl}, where  the GW170817
restriction (\ref{GW17}) was satisfied  under the independent
assumptions,
 \begin{equation}
\kappa^2\ddot\xi\ll 1,\qquad \kappa^2H\dot\xi\ll 1\,.
 \label{ddxism}  \end{equation}
In Ref.~\cite{Oikonomou:2024etl},  these limitations were
fulfilled during the inflationary dynamics when the Gauss-Bonnet
scalar coupling function was chosen as follows:
 \begin{equation}
\xi(\phi)=-\frac\lambda {V(\phi)}\, .
 \label{xiV}  \end{equation}
In this case the coupling function $\xi$ depends only on a choice
of the potential $V(\phi)$. Several EGB scenarios having the
coupling function $\xi$ related with potentials via
Eq.~(\ref{xiV}) were suggested in Ref.~\cite{Oikonomou:2024etl}:
 \begin{equation}
\begin{array}{clclcl}
 \mathrm{I.}  & V(\phi)=M\Big(1-\dfrac\delta{\kappa\phi}\Big), &
 \mathrm{II.} & V=M\Big(1-\dfrac\delta{\kappa^2\phi^2}\Big), &
 \mathrm{III.}& V=M\Big(1-\dfrac\delta{\kappa\phi}\Big)^2,\rule{0pt}{1.4em}\\
 \mathrm{IV.} & V(\phi)=M\Big(1-\dfrac\delta{\kappa\phi}\Big)^{1/2},\rule{1.0em}{0pt} &
 \mathrm{V.}  & V=M\Big(1-\dfrac\delta{\kappa\phi}\Big)^{3/2},\rule{1.0em}{0pt} &
 \mathrm{VI.} & V=M\dfrac{(\kappa\phi)^2}{\delta+(\kappa\phi)^2}.\rule{0pt}{1.7em}
\end{array}
 \label{6V}  \end{equation}
These 6 models can satisfy the GW conditions (\ref{GW17}),
(\ref{ddxism}) with inflationary perturbations being adiabatic
under suitable choice of their model parameters, in particular,
these conditions are satisfied under  $\delta=10^{-3}$ and
$\tilde\lambda=10^{-18}$
\cite{Oikonomou:2024etl,OdintsovO:2026veu} for the first model I
and similar small $\tilde\lambda\in[10^{-20},10^{-18}]$ for other
5 models. Here and below we use the dimensionless parameter from
Eq.~(\ref{xiV}),
 \begin{equation}
\tilde\lambda=\lambda \cdot\kappa^4\,.
 \label{tlambda}  \end{equation}
Note that $\tilde\lambda$ is equivalent to the resulting value of
$\lambda$ after introducing the units where $\kappa=1$, that was
made in Ref.~\cite{OdintsovO:2026veu,OdintsovO:2026veu} for
numerical estimations. In this paper, we retain  more general
units  where $\kappa=\sqrt{8\pi G}\ne 1$ (with only $c=1$), so the
relations (\ref{cGW}), (\ref{ddxism}) keep their above mentioned
form.

Along with $\tilde\lambda$ we introduce here the following
dimensionless parameters and variables
\cite{Odintsov:2022zrj,OdintsovOS:2025kyw}:
 \begin{equation}
 \Omega_V=\frac{\kappa^2M}{3H_0^2},\quad\;\Omega_m^0=\frac{\kappa^2\rho_m^0}{3H_0^2}; \qquad
 E=\frac H{H_0},\quad\; \varphi=\kappa\phi,\quad\; \psi=\frac{\kappa}{H_0}\dot\phi,\quad\; x=\log a.
 \label{dimen}
 \end{equation}
All 6 variants (\ref{6V}) of the potential $V$ may be rewritten
as,
 \begin{equation}
  V(\varphi)=M\cdot v_i(\varphi),\qquad i=\mathrm{I},\mathrm{II},\dots,\mathrm{VI}\,,
 \label{Vvi}
 \end{equation}
 where $$v_\mathrm{I}(\varphi)=1-\frac\delta\varphi,\quad
 v_\mathrm{II}(\varphi)=1-\frac\delta{\varphi^2},\;\;\dots,\;
 v_\mathrm{VI}(\varphi)=\frac{\varphi^2}{\delta+\varphi^2}.$$

In this notation the dynamical equations (\ref{eq1}) and
(\ref{eqphi}) with the energy density $\rho$ (\ref{rhoXr}) can be
expressed as:
 \begin{eqnarray}
E^2&=&\Omega_m^0\big(a^{-3}+X_ra^{-4}\big)+\frac{1}{6}\psi^2+\Omega_Vv_i(\varphi)+
\frac{4\tilde\lambda}{3\Omega_V}E^3\psi\frac{v_i'(\varphi)}{v_i^2}\,,\label{eq12} \\
\frac{d\psi}{dx}&+&3\psi+3\frac{\Omega_V}{E}v_i'(\varphi)+4\frac{\tilde\lambda}{\Omega_V}
E^2\bigg(E+\frac{dE}{dx}\bigg)\frac{v_i'(\varphi)}{v_i^2}=0\, . \label{eqphi2}
\end{eqnarray}
The remaining equation (\ref{eq2}) is not used further, because it is the consequence of
Eqs.~(\ref{eq1}), (\ref{eqphi}) and the continuity equation (\ref{cont}). For all 6
variants (\ref{6V}) of the potential $V=M\cdot v_i(\varphi)$ the derivatives
$v_i'(\varphi)$ have the factor $\delta$. In Eq. (\ref{eqphi2})  we used the relation
$\frac d{dt}=H\frac d{dx}$ leading to the expression for $\varphi$:
\begin{equation}
  \varphi(x)=\int\frac{\psi(x)}{E(x)}\,dx\,.
\label{vphi}
\end{equation}

The system of equations (\ref{eq12}), (\ref{eqphi2}) can be solved numerically
 \cite{Odintsov:2022zrj,OdintsovOS:2025kyw} in the direction ``to the past'', if
 we fix the initial conditions at the present time ($x=0$ or $a=1$), choose the model and values of the
following free model parameters:
 \begin{equation}
 \Omega^0_m,\quad \Omega_V,\quad H_0,\quad\tilde\lambda,\quad\delta,\quad\varphi_0\, .
\label{6param}\end{equation}

\begin{figure}[th]
\centerline{ \includegraphics[scale=0.66,trim=5mm 0mm 2mm
-1mm]{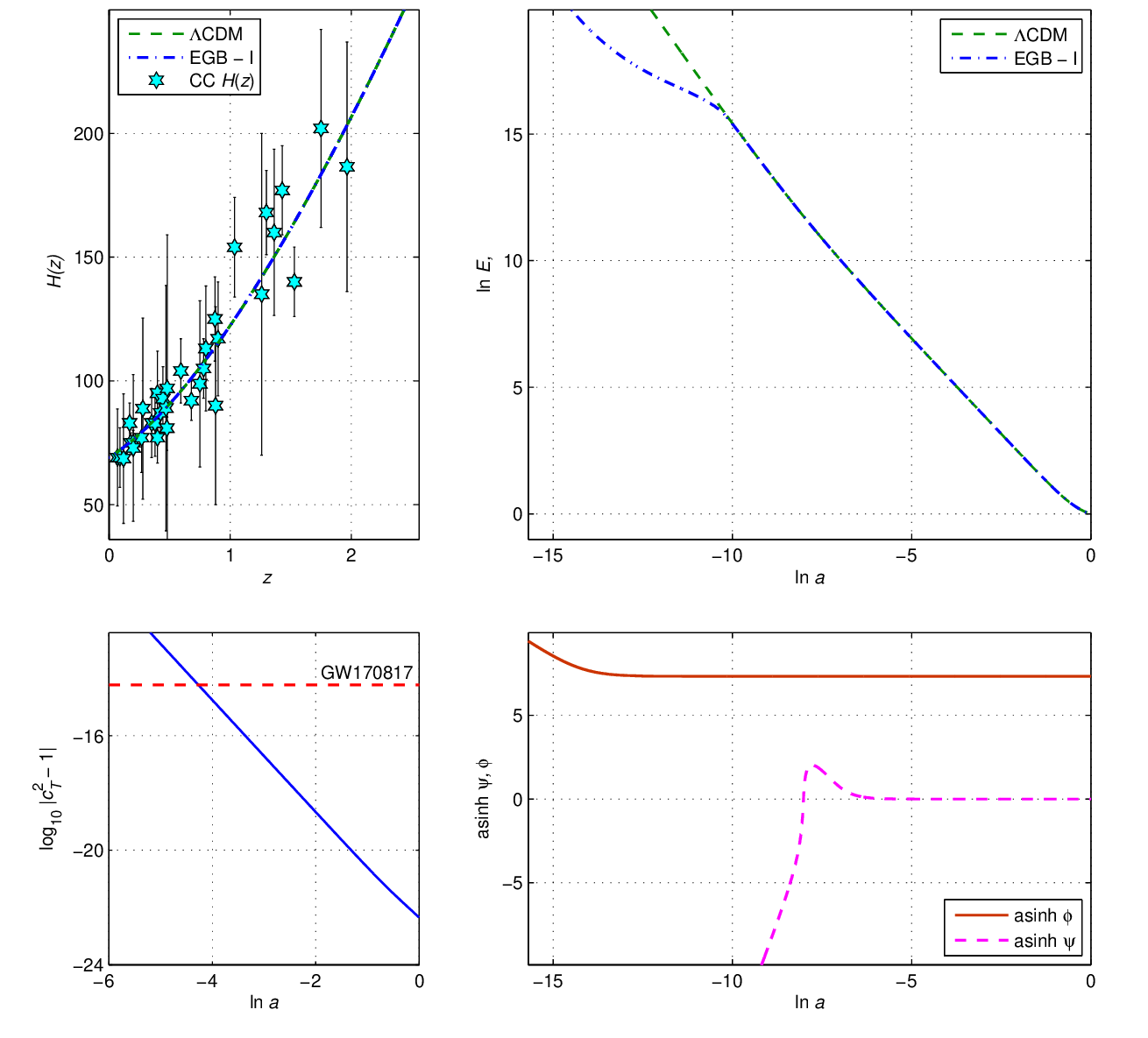}} \caption{Evolution of the Hubble parameter $H(z)$
with the observational data (the top-left panel), the normalized
Hubble parameter $E=H/{H_0}$ (the top-right panel), the scalar
field $\varphi=\kappa\phi$, $\psi=\dot\phi/H_0$, the GW speed
deviation $\Delta_\mathrm{GW}=|c_T^2-1|$ versus $x=\ln a$ for the
EGB model  I (\ref{6V}) and the $\Lambda$CDM model with the same
$\Omega_m^0=0.3053$, $H_0=68.95$ km/s/Mpc,
$\tilde\lambda=3.9\cdot10^{-6}$,
 $\delta=6.97\cdot10^{-4}$, $\varphi_0=763$. }
  \label{F1}
\end{figure}

The initial conditions include the values for $E$  (naturally
$E\big|_{x=0}=H_0/H_0=1$), $\varphi$,
\begin{equation}
 E\big|_{x=0}=1, \qquad \varphi\big|_{x=0}=\varphi_0
\label{init}
\end{equation}
and also $\psi_0$, that is determined via Eq.~(\ref{eq12}) at $x=0$:
\begin{equation}
\psi\big|_{x=0}=-\frac{4\tilde\lambda}{\Omega_V}\frac{v_i'(\varphi_0)}{v_i^2(\varphi_0)}\pm\sqrt{\bigg(\frac{4\tilde\lambda
v_i'(\varphi_0)}{\Omega_Vv_i^2}\bigg)^2-6\big[\Omega_m^0(1+X_r)+\Omega_Vv_i(\varphi_0)-1\big]}\,.
\label{psi0}
\end{equation}
Starting from the initial point with the conditions (\ref{init}),
(\ref{psi0}), we integrate numerically  Eq.~(\ref{eqphi2}) with
respect to $\psi$, calculating at every step $\varphi(x)$ as the
integral (\ref{vphi}) and $E(x)$ from the equation (\ref{eq12})
(estimating  $\frac{dE}{dx}$ from previous steps). The resulting
evolution of the normalized Hubble parameter $E(a)$ and the scalar
field  $\varphi(a)$, $\psi(a)$ for the model I with
$v_\mathrm{I}(\varphi)=1-\frac\delta\varphi$ is illustrated in
Fig~\ref{F1}. Here we show the solution $E(a)$, $\varphi(a)$ with
the best fitted parameters satisfying observational limitations,
considered in the nest section. The best fitted model parameters
for this solution are given in Table~\ref{Estim}, in particular,
here $\Omega_m^0=0.3053$ and $H_0=68.95$ km/(s$\cdot$Mpc). The
evolution of $E(a)$ and $H(z)$ for the EGB model I is compared
with that of the $\Lambda$CDM model having the same $\Omega_m^0$
and $H_0$. Under these conditions, both models behave very
similarly at redshifts $z<100$ and deviate only at a more early
epoch $z>10^4$ (see Fig~\ref{F1}).

In the bottom-left panel of Fig~\ref{F1} the evolution of the GW
speed deviation,
 \begin{equation}
\Delta_\mathrm{GW}=|c_T^2-1|
 \label{DeltaGW}  \end{equation}
is shown for the EGB model I with the mentioned parameters in comparison to the GW170817
restriction (\ref{GW17}). As was mentioned above, suitable solutions in all viable EGB
models should satisfy the GW170817 restriction (\ref{GW17})
\cite{LIGOScientific:2017vwq,Ezquiaga:2017ekz} with $c_T$ in the form (\ref{cGW}), this
restriction can be rewritten in notation (\ref{tlambda}), (\ref{dimen}), (\ref{Vvi}) and
(\ref{DeltaGW}) as follows:
 \begin{equation}
\Delta_\mathrm{GW}=\bigg|\frac{4(\ddot\xi-H\dot\xi)}{\kappa^{-2}-4H\dot\xi}\bigg|=
 \frac{4\tilde\lambda\big|E[\psi'(x)-\psi]{v_i'}+\psi^2(v_i''-2{v_i'}^2/v_i)\big|}
 {|3\Omega_Vv_i^2-4\tilde\lambda E\psi v_i'|} <6\cdot10^{-15}.
 \label{cGW17}  \end{equation}
The GW deviation $\Delta_\mathrm{GW}$ in the left hand side if
this inequality for 6 EGB models (\ref{6V}) takes the forms:
 \begin{equation}
 \begin{array}{ll}
\Delta_\mathrm{GW}=|c_T^2-1|={} & \\
\mathrm{I}\;\;:\;\;\dfrac{4\tilde\lambda\delta\big|E(\psi'-\psi)-{2\psi^2}/(\varphi-\delta)\big|}
 {|3\Omega_V(\varphi-\delta)^2-4\tilde\lambda\delta E\psi|}, &
\;\;\mathrm{II}\;:\;\;\dfrac{8\tilde\lambda\delta\big|E(\psi'-\psi)\varphi-\psi^2\frac{3\varphi^2+\delta}{\varphi^2-\delta}\big|}
 {|3\Omega_V(\varphi^2-\delta)^2-8\tilde\lambda\delta E\psi\varphi|}, \\
\mathrm{III}:\;\;\dfrac{8\tilde\lambda\delta\big|E(\psi'-\psi)\varphi-\psi^2\frac{2\varphi+\delta}{\varphi-\delta}\big|}
 {|3\Omega_V(\varphi-\delta)^3-8\tilde\lambda\delta E\psi\varphi|}, &
\;\;\mathrm{IV}:\;\;\dfrac{2\tilde\lambda\delta\big|E(\psi'-\psi)-\psi^2\big(2+\frac{3\delta}{2(\varphi-\delta)}\big)/\varphi\big|}
 {|3\Omega_Vv_\mathrm{IV}^3\varphi^2-2\tilde\lambda\delta E\psi|}, \\
\mathrm{V}\;:\;\;\dfrac{2\tilde\lambda\delta\big|E(\psi'-\psi)-\psi^2\frac{2\varphi-\delta}{\varphi(\varphi-\delta)}\big|}
 {|\Omega_V(\varphi-\delta)^2\sqrt{1-\delta/\varphi}-2\tilde\lambda\delta E\psi|}, &
\;\;\mathrm{VI}:\;\;\dfrac{8\tilde\lambda\delta\big|E(\psi'-\psi)\varphi-3\psi^2|}
 {|3\Omega_V\varphi^4-8\tilde\lambda\delta E\psi\varphi|}.
 \end{array}
 \label{cGW1716}  \end{equation}
For the model I, this expression behaves as
$\Delta_\mathrm{GW}=|c_T^2-1|\sim a^{-2}$ at late times as can be
seen in the bottom-left panel of Fig~\ref{F1}. Hence the
restriction (\ref{cGW17}) is violated at early times when $z>70$
(or $x=\ln a<-4.27$). However, the neutron star merger event
GW170817 \cite{LIGOScientific:2017vwq,Ezquiaga:2017ekz} is
associated with redshift $z=0.008^{+0.002}_{-0.003}$ and at
redshifts $z\le0.01$ the GW speed deviation
$|c_T^2-1|<4.7\cdot10^{-23}$, that satisfies the restriction
(\ref{cGW17}) with the advantage of 8 orders of magnitude.
Moreover, this advantage can be enhanced, as will be explained
below. For other EGB models (\ref{6V}) the deviation
$\Delta_\mathrm{GW}=|c_T^2-1|$ behaves similarly or better as can
be seen in Table~\ref{Estim}.
The observational limitations restrict the model parameters
(\ref{6param}) of the EGB scenarios (\ref{6V}) in such a manner,
that only solutions behaving closely to $\Lambda$CDM model during
their late-time evolution can satisfy the mentioned limitations.
This type of evolution for the model I is shown in Fig~\ref{F1},
other five EGB scenarios (\ref{6V}) behave similarly. Such a
behavior can take place for all 6 variants of the potential $V$,
if values $\tilde\lambda$ are small enough and the scalar
$\varphi$ approaches a constant value at late times. In this case
the potential $V(\varphi)\simeq V(\varphi_0)$ is close to a
constant, it plays the role of the $\Lambda$ term in the equation
(\ref{eq1}) that reduces to the $\Lambda$CDM form
\begin{equation}
3H^2\simeq\kappa^2\big(\rho+V),\qquad V\simeq\Lambda\,.
 \label{eq1L}
\end{equation}
These  $\Lambda$CDM-like late-time solutions appear when
$\varphi\simeq{}$const at late times, in other words, $\psi\simeq
0$. These conditions are possible, if the right hand side in
Eq.~(\ref{psi0}) is close to zero, in other words, the sign here
is ``+'', the first term should be small,
\begin{equation}
\frac{4\tilde\lambda v_i'(\varphi_0)}{\Omega_Vv_i^2(\varphi_0)}\ll1\,, \label{psi01}
\end{equation}
and the radical expression in Eq.~(\ref{psi0}) should vanish or be close to zero:
\begin{equation}
\bigg(\frac{4\tilde\lambda
v_i'(\varphi_0)}{\Omega_Vv_i^2(\varphi_0)}\bigg)^2-6\big[\Omega_m^0(1+X_r)+\Omega_Vv_i(\varphi_0)-1\big]\simeq0\,.
\label{psi00}
\end{equation}
If the conditions (\ref{psi01}), (\ref{psi00}) are not satisfied,
the normalized Hubble parameter $E(a)$ strongly deviates from the
$\Lambda$CDM behavior during its late-time evolution for all
considered EGB models. As was mentioned above, such solutions do
not satisfy the observational data tests described in the next
section. Moreover, for all 6 EGB models (\ref{6V}) we investigated
the GW restriction (\ref{cGW17}) and may conclude that only
solutions behaving with $\varphi\simeq{}$const at late times as a
consequence of the conditions (\ref{psi01}), (\ref{psi00}) can
satisfy the mentioned observational restrictions. The condition
(\ref{psi00}) is the connection between the free model parameters
$\Omega_m^0$, $\Omega_V$, $\tilde\lambda$, $\delta$, $\varphi_0$.
Using this  connection we can express one of these parameters via
the remaining ones. It is convenient to express  $\Omega_V$ from
Eq.~(\ref{psi00}) considered as a rigid equality and exclude
$\Omega_V$ from the set (\ref{6param}) of free model parameters in
our further calculations. We should also note that above mentioned
requirement $$\tilde\lambda\ll 1$$ for the coupling constant
$\tilde\lambda$ (\ref{xiV}), (\ref{tlambda}) may be  revised and
generalized to,
\begin{equation}
\tilde\lambda\delta \ll 1\,.
 \label{lambde}
\end{equation}
It is the consequence of the following fact: for all 6 EGB models (\ref{6V}) derivatives
$v_i'(\varphi)$ have the factor $\delta$, hence the coupling constant $\tilde\lambda$
enters into all dynamical equations  with the factor $\delta$. For example, the
dynamical equations (\ref{eq12}) and (\ref{eqphi2}) for the models I and VI take the
form:
 \begin{eqnarray}
E^2&=&\Omega_m^0\big(a^{-3}+X_ra^{-4}\big)+\frac{1}{6}\psi^2+\Omega_V\Big(1-\frac\delta\varphi\Big)+
\frac{4\tilde\lambda\delta}{3\Omega_V}\frac{E^3\psi}{(\varphi-\delta)^2}\,,\label{eq11} \\
\frac{d\psi}{dx}&+&3\psi+3\frac{\Omega_V\delta}{E\varphi^2}+4\frac{\tilde\lambda\delta}{\Omega_V}
E^2\frac{E+\frac{dE}{dx}}{(\varphi-\delta)^2}=0\quad\mbox{ model I};\label{eqphi1}\\
E^2&=&\Omega_m^0\big(a^{-3}+X_ra^{-4}\big)+\frac{1}{6}\psi^2+\Omega_V\frac{\varphi^2}{\varphi^2+\delta}+
\frac{8\tilde\lambda\delta}{3\Omega_V}\frac{E^3\psi}{\varphi^3}\,,\label{eq16} \\
\frac{d\psi}{dx}&+&3\psi+6\frac{\Omega_V\delta\varphi}{E(\varphi^2+\delta)^2}+8\frac{\tilde\lambda\delta}{\Omega_V}
E^2\frac{E+\frac{dE}{dx}}{\varphi^3}=0\quad\mbox{ model VI} . \label{eqphi6}
\end{eqnarray}
More precisely, in equations (\ref{eq12}), (\ref{eqphi2}),
(\ref{psi00}) and in the GW speed restrictions (\ref{cGW17}),
(\ref{cGW1716}) the coupling constant $\tilde\lambda$ always
appears in the combination $\tilde\lambda\delta/\Omega_V$.
However, the inequality,
\begin{equation}
\frac{\tilde\lambda\delta}{\Omega_V}\ll 1
 \label{lambdeOmV}
\end{equation}
for viable solutions is equivalent to the inequality
(\ref{lambde}), because  in our approach $\Omega_V$ is determined
from Eq.~(\ref{psi00}) and its values appear to be of order 1. For
the best fitted model parameters, described in the nest section,
the values $\Omega_V$ are close to $1-\Omega_m^0$. Notably, the
conditions (\ref{psi01}) and (\ref{psi00}) are naturally satisfied
by the considered EGB models in the parameter regime considered in
this work. Also the scalar field is not required to approach
mathematically a constant for the whole post-inflationary regime,
just at late times. The scalar field itself drives inflation
assisted by the GB term, and then during the reheating
oscillations and the subsequent damping period, the scalar field
can be effectively frozen at a specific value, which freezes and
remains frozen until late times. Its the residual velocity and
acceleration that must become sufficiently small at late times.

\section{Observational Tests} \label{Data}

To confront the considered EGB models  (\ref{action}),
(\ref{xiV}), (\ref{6V}) with observational data, we apply the
methods developed in the  previous papers
\cite{Odintsov:2022zrj,OdintsovOS:2025kyw,OdintsovSGS_Axi:2023,OdintsovSGS_LnAx:2024,OdintsovSGS_game:2024,Odintsov:2025jfq,Odintsov:2026fyc,Odintsov:2026mjb}.
We include into considerations observable parameters of Type Ia
Supernovae (SNe Ia) from the Pantheon+ catalogue
\cite{PantheonP:2022}, the Dark Energy Spectroscopic Instrument
(DESI) measurements \cite{DESI:2025zgx} of Baryon Acoustic
Oscillations (BAO),  the Hubble parameter measurements $H(z)$  for
a set of different redshifts $z$ or Cosmic Chronometers (CC) and
observable parameters of Cosmic Microwave Background radiation
(CMB) \cite{Planck2018}.

For SNe Ia data we use the Pantheon+ catalogue \cite{PantheonP:2022} containing
$N_{\mathrm{SN}}=1701$ datapoints of the observed distance moduli $\mu_i^\mathrm{obs}$
at redshifts $z_i$ and calculate the $\chi^2$ function:
\begin{equation}
\chi^2_{\mathrm{SN}}(\theta_1,\dots)=\min\limits_{H_0} \sum_{i,j=1}^{N_\mathrm{SN}}
 \Delta\mu_i\big(C_{\mathrm{SN}}^{-1}\big)_{ij} \Delta\mu_j\ ,\qquad 
 \Delta\mu_i=\mu^\mathrm{th}(z_i,\theta_1,\dots)-\mu^\mathrm{obs}_i\ .
  \label{chiSN}
\end{equation}
Here $C_{\mbox{\scriptsize SN}}$ is the covariance matrix \cite{PantheonP:2022} and
 theoretical estimates of $\mu(z)$ are expressed as follows:
\begin{equation}
 \mu^\mathrm{th}(z) = 5 \log_{10} \frac{(1+z)\,D_M(z)}{10\mbox{pc}},\qquad
 D_M(z)= c \int\limits_0^z\frac{d\tilde z}{H(\tilde z)}.
 \label{muDM}
\end{equation}
For the Hubble parameter data $H(z)$ we include here $N_H=34$ datapoints of
$H^\mathrm{obs}(z_i)$l, named also Cosmic Chronometers (CC),  used earlier in the
 paper \cite{Odintsov:2026mjb} and tabulated in Ref.~\cite{Bhattacharjee:2025xeb}.
 The corresponding  $\chi^2$ function  yields:
 \begin{equation}
\chi^2_{H}= \sum_{i=1}^{N_H} \left[\frac{H^\mathrm{obs}(z_i)
 -H^\mathrm{th}(z_i; \theta_k)}{\sigma_{H,i}}\right]^2 \, .
 \label{chiH}
\end{equation}
\begin{figure}[bh]
\centerline{ \includegraphics[scale=0.64,trim=5mm 0mm 2mm
-1mm]{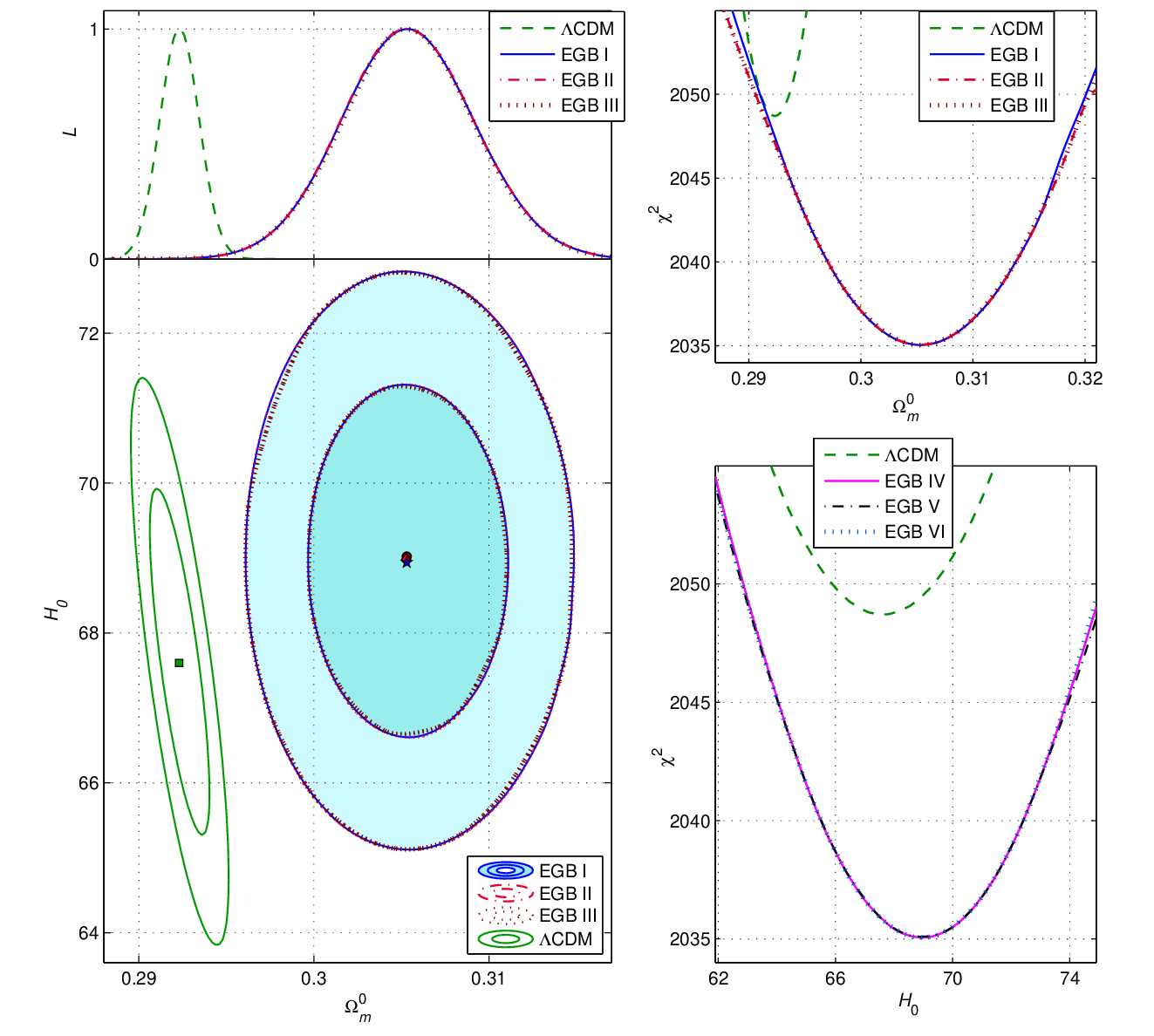}} \caption{Contours plots at $1\sigma$, $2\sigma$ CL
in the $\Omega_m^0-H_0$ plane, likelihoods and one-parameter
distributions $\chi^2(\Omega_m^0)$ and $\chi^2(H_0)$ for 6 EGB
models (\ref{6V}) and $\Lambda$CDM model. }
  \label{F2}
\end{figure}
For the BAOs we use the DESI DR2 data \cite{DESI:2025zgx}
including the observed values,
 \begin{equation}
\frac{D_M(z)}{r_d},\qquad\frac{D_H(z)}{r_d}=\frac{c}{H(z)\,r_d},\qquad
\frac{D_V(z)}{r_d}=\frac{(zD_H D_M^2)^{1/3}}{r_d},
 \label{parBAO}
\end{equation}
where the transverse comoving distance $D_M$ is the integral (\ref{muDM}) and  the
comoving sound horizon $r_d=r_s(z_d)$ is also calculated as the integral
\cite{OdintsovSGS_Axi:2023,OdintsovSGS_LnAx:2024,OdintsovSGS_game:2024}:
 \begin{equation}
r_s(z)=  \int_z^{\infty} \frac{c_s(\tilde z)}{H (\tilde z)}\,d\tilde
z=\frac1{\sqrt{3}}\int_0^{1/(1+z)}\frac{da}
 {a^2H(a)\sqrt{1+\big[3\Omega_b^0/(4\Omega_\gamma^0)\big]a}}\,.
  \label{rs2}\end{equation}
Here $z_d$ being the redshift at the end of the baryon drag era,
estimated by the Planck 2018 data \cite{Planck2018} along with the
baryon and radiation fractions $\Omega_b^0$, $\Omega_\gamma^0$
respectively. We use the observational value $D_V(z_1)/r_d$ at
$z_1=0.295$ and 7 data points with $D_M(z_i)/r_d$ and
$D_H(z_i)/r_d$ for higher redshifts $z_i$ from the DESI DR2 data
\cite{DESI:2025zgx}. The corresponding $\chi^2$ function is
 \begin{equation}
\chi^2_{\mathrm{BAO}}(\theta_1,\dots)=\bigg[\frac{\Delta_V(z_1)}{\sigma_V(z_1)}\bigg]^2
+\sum_{i=2}^8 [\Delta_M(z_i)\;\,\Delta_H(z_i)]\,C^i_{M,H}
\bigg[\begin{array}{c}\!\Delta_M(z_i)\!\\ \Delta_H(z_i)\end{array}\bigg],
 \label{chiB}
\end{equation}
where
$$\Delta_q=\Big(\frac{D_q}{r_d}\Big)^\mathrm{th}-\Big(\frac{D_q}{r_d}\Big)^\mathrm{obs}$$
with $q=V,\,M,\,H$; $C^i_{M,H}$ are the covariance matrices, including the errors
$\sigma_q(z_i)$ and the cross-correlation coefficients  $r^i_{M,H}$ between
$D_M(z_i)/r_d$ and $D_H(z_i)/r_d$.


In this paper, the CMB observational parameters according to
Refs.~\cite{OdintsovOS:2025kyw,OdintsovSGS_game:2024,Planck2018} include the set
 \begin{equation}
\mathbf{x}=\left(R,\ell_A,\omega_b \right)\, ,\quad
R=\sqrt{\Omega_m^0}\frac{H_0D_M(z_*)}c\, ,\quad \ell_A=\frac{\pi D_M(z_*)}{r_s(z_*)}\, ,
\quad\omega_b=\Omega_b^0h^2
  \label{parCMB}
\end{equation}
 with the data priors \cite{Chen:2018dbv}
 $$
\mathbf{x}^\mathrm{Pl}=\left( R^\mathrm{Pl},\ell_A^\mathrm{Pl},\omega_b^\mathrm{Pl}
\right) =\left( 1.7428\pm0.0053,\;301.406\pm0.090,\;0.02259\pm0.00017 \right)
$$
 for scenarios with  $\Lambda$CDM-like asymptotic behavior and zero spatial curvature.
The comoving sound horizon  $r_s(z_*)$ is calculated as the
integral (\ref{rs2}), where the redshift $z_*$ related to the
photon-decoupling epoch is estimated following
Refs.~\cite{OdintsovSGS_Axi:2023,Chen:2018dbv,HuSugiyama95}. Using
the covariance matrix $C_{\mathrm{CMB}}=\| \tilde
C_{ij}\sigma_i\sigma_j \|$ \cite{Chen:2018dbv}, we calculate the
$\chi^2$ function,
 \begin{equation}
\chi^2_{\mathrm{CMB}}=\min_{\omega_b,H_0}\Delta\mathbf{x}\cdot
C_{\mathrm{CMB}}^{-1}\left( \Delta\mathbf{x} \right)^{T}\, ,\quad \Delta
\mathbf{x}=\mathbf{x}-\mathbf{x}^\mathrm{Pl}\,.
 \label{chiCMB}
\end{equation}
Note that the  CMB observational parameters (\ref{parCMB}) are related to the
recombination epoch (at redshifts of order 1000), whereas the mentioned SNe Ia and CC
datapoints inform us about late times at $z<2.4$. DESI BAO parameters (\ref{parCMB}) are
also measured for  $z<2.4$, but they are determined via the sound horizon $r_d=r_s(z_d)$
and this value in the form (\ref{rs2}) essentially depends on behavior of the Hubble
parameter $H(z)$ at $z\sim1000$. This dependence will be seen in the next section, where
the results of calculations are presented and discussed.
\begin{figure}[bh]
\centerline{ \includegraphics[scale=0.64,trim=5mm 0mm 2mm
-1mm]{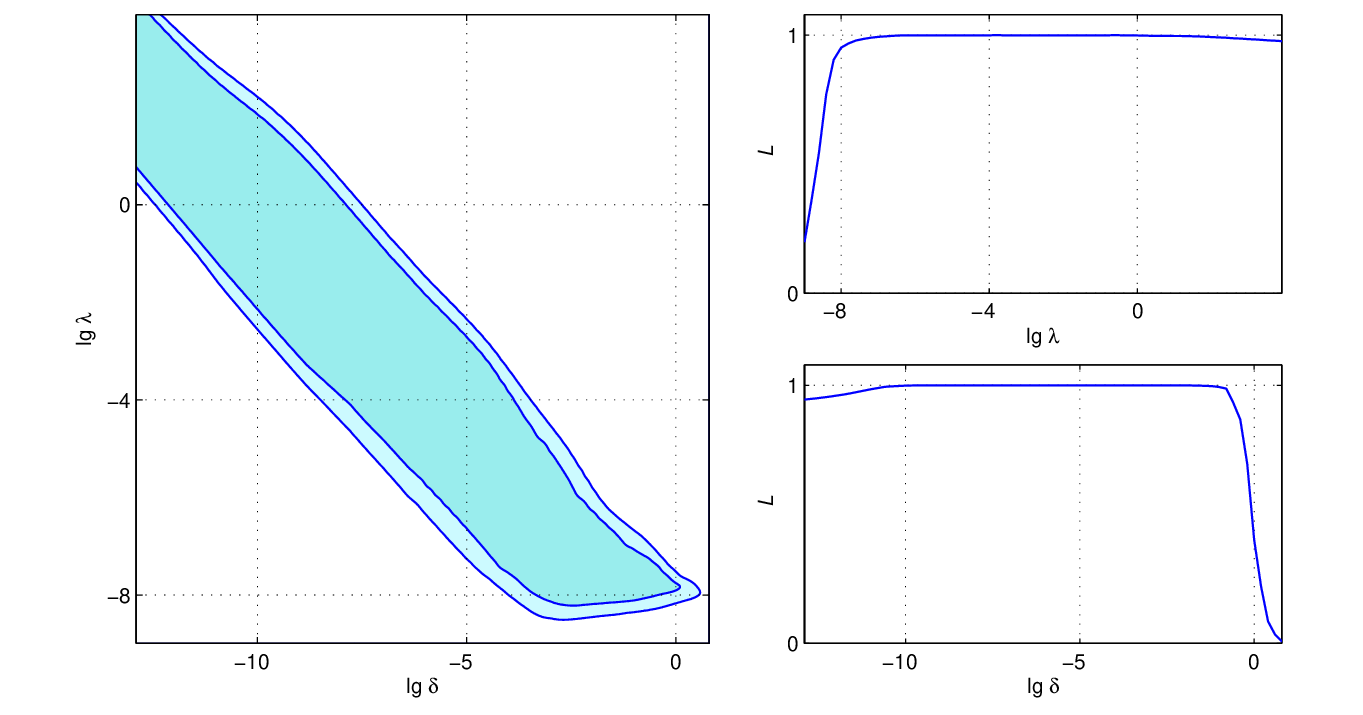}}
 \caption{For EGB model I with $v_\mathrm{I}=1-\frac\delta\varphi$ contours plots at $1\sigma$,
$2\sigma$ CL are depicted in the $\delta-\tilde\lambda$ plane with
likelihoods $\mathcal{L}(\tilde\lambda)$, $\mathcal{L}(\delta)$ in
logarithmic scales. }
  \label{F3}
\end{figure}

\section{Results and discussion}
\label{Results}

To compare predictions for the EGB models (\ref{action}),
(\ref{xiV}), (\ref{6V}) with the observational datasets described
in the previous section, we calculate the corresponding $\chi^2$
function (\ref{chiSN}), (\ref{chiH}), (\ref{chiB}), (\ref{chiCMB})
for each dataset and investigate the total function
$\chi^2\equiv\chi^2_{\mathrm{tot}}$ is the sum over all of them:
\begin{equation}
\chi^2=\chi^2_{\mathrm{SN}}+\chi^2_H+\chi^2_{\mathrm{BAO}}+\chi^2_{\mathrm{CMB}}\; .
\label{chitot}
\end{equation}
For this $\chi^2$ function, we fit its free parameters
(\ref{6param}) and compare 6 EGB models (\ref{action}),
(\ref{xiV}), (\ref{6V}) to each other and to the $\Lambda$CDM
model having the standard Hubble rate,
\begin{equation} \label{HLCDM}
 H^2=H^2_0\big[\Omega_m^0(a^{-3}+ X_r a^{-4})+\Omega_\Lambda\big],\qquad\Omega_\Lambda=1-\Omega_m^0(1+ X_r)\,.
 \end{equation}
In our numerical calculations, procedures of grid spacing and
minimizing $\chi^2$ we use the approaches developed in the
previous papers
\cite{OdintsovSGS_game:2024,Odintsov:2025jfq,Odintsov:2026fyc,Odintsov:2026mjb}.
For each pair of chosen model parameters  (\ref{6param}) of the
EGB models we search the minimum of $\chi^2$ over other
parameters. Recall that we work with $N_p=5$ model parameters
(\ref{6param}), because $\Omega_V$ is determined from
Eq.~{\ref{psi00}}. The prior ranges for the model parameters are
natural for $\Omega_m^0$ and $H_0$ and appeared to be extremely
wide for $\tilde\lambda$, $\delta$, $\varphi_0$:
 \begin{equation}\label{Priors1}
\Omega_m^0\in[0.1,0.5];\quad H_0\in[50,100]\;\,\frac{\mathrm{km}}{\mathrm
{s\,Mpc}};\quad
\tilde\lambda\in[10^{-16},10^4];\quad\delta\in[10^{-18},10];\quad\varphi_0\in[0,10^5]\,.
\end{equation}
The results of calculations related to the $\Omega_m^0-H_0$ plane
are depicted in Fig.~\ref{F2}, they include contour plots at
$1\sigma$ (68.27\%),  $2\sigma$ (95.45\%) confidence levels (CL),
corresponding likelihoods and one-parameter distributions for 6
EGB models (\ref{6V}) in comparison to the $\Lambda$CDM model.

The results of calculations are unexpected: for all 6 variants (\ref{6V}) of
$V(\varphi)$ in EGB models the calculated two-parameter distributions
 \begin{equation}
\chi^2(\Omega_m^0,H_0)=\min\limits_{\tilde\lambda,\delta,\varphi_0}\chi^2(\Omega_m^0,\tilde\lambda,\delta,\varphi_0,H_0)
 \label{2param}\end{equation}
appeared to be very close to each other, in the bottom-left panel
of  Fig.~\ref{F2} one can see almost coinciding $1\sigma$ and
$2\sigma$ contour plots for the EGB models (\ref{6V}) I, II, III.
The corresponding minimum points for $\chi^2$ labelled with
different symbols (the star, diamond and circle for models I, II,
III respectively) are also very close. The descending
one-parameter distributions $\chi^2(\Omega_m^0)$, $\chi^2(H_0)$,
obtained by minimizing over all the other parameters, and
likelihoods,
\begin{equation}
\mathcal{L}(\Omega_m^0)\propto \exp\left[-\frac12\chi^2(\Omega_m^0)\right]
\label{likelihood}
\end{equation}
are also almost coinciding for the mentioned scenarios and for the  EGB models
(\ref{6V}) IV, V, VI. For the last 3 models the distributions $\chi^2(H_0)$ are depicted
in the bottom-right panel of  Fig.~\ref{F2}: they also behave very closely with other
EGB scenarios in the $\Omega_m^0-H_0$ plane and if we compare their likelihoods
$\mathcal{L}(\Omega_m^0)$. We do not show all contour plots to avoid a sophisticated
picture with numerous coinciding lines. Small differences between these 6 EGB scenarios
may be seen in Table~\ref{Estim}, where the best fits with $1\sigma$ errors and
$\min\chi^2$ for all considered models are tabulated.

We see in Fig.~\ref{F2} and in Table~\ref{Estim} that the best
fits of the $\Lambda$CDM model essentially differ from those for
six EGB models (\ref{6V}). In particular, the $\Lambda$CDM
estimate $\Omega_m^0=0.2923\pm0.0011$ has more than 3$\sigma$
difference with the averaged EGB value
$\Omega_m^0=0.3053\pm0.004$.

This difference appears in consequence of different early-time
evolution of the $\Lambda$CDM model from one side and the EGB
scenarios (\ref{6V}) from another side. In these EGB models only
solutions with $\Lambda$CDM-like behavior (in other words,
satisfying conditions (\ref{psi01}) and (\ref{psi00})) can
describe the observational data from section \ref{Data}. These
solutions coincide with the $\Lambda$CDM behavior for the same
$\Omega_m^0$ during their late-time evolution at $z<100$. This
coincidence can be seen in Fig.~\ref{F1} for model I, but it takes
place for all the considered EGB models. If we test these
scenarios with only late-time SNe Ia and $H(z)$ CC observational
data, predictions of the EGB models will coincide with
$\Lambda$CDM predictions.

However, at redshifts $z$ of order 1000, the normalized Hubble
parameter $E(a)$ of the EGB models deviates from its $\Lambda$CDM
evolution (see Fig.~\ref{F1}). This deviation leads to different
values of the comoving sound horizon $r_d=r_s(z_d)$ and $r_s(z_*)$
(\ref{rs2}) and, hence, to different estimations of BAO and CMB
parameters (\ref{parBAO}) and (\ref{parCMB}) in the framework of
these models. This difference in $\chi^2_{\mathrm{BAO}}$ and
$\chi^2_{\mathrm{CMB}}$ is the reason of the difference in the
absolute minimum of the total $\chi^2$ function (\ref{chitot})
that can be seen in the right panels of Fig.~\ref{F2}: for the
$\Lambda$CDM model $\min\chi^2\simeq2048.71$, but for the EGB
model I $\min\chi^2\simeq2035.05$.
\begin{figure}[bh]
\centerline{ \includegraphics[scale=0.64,trim=5mm 0mm 2mm
-1mm]{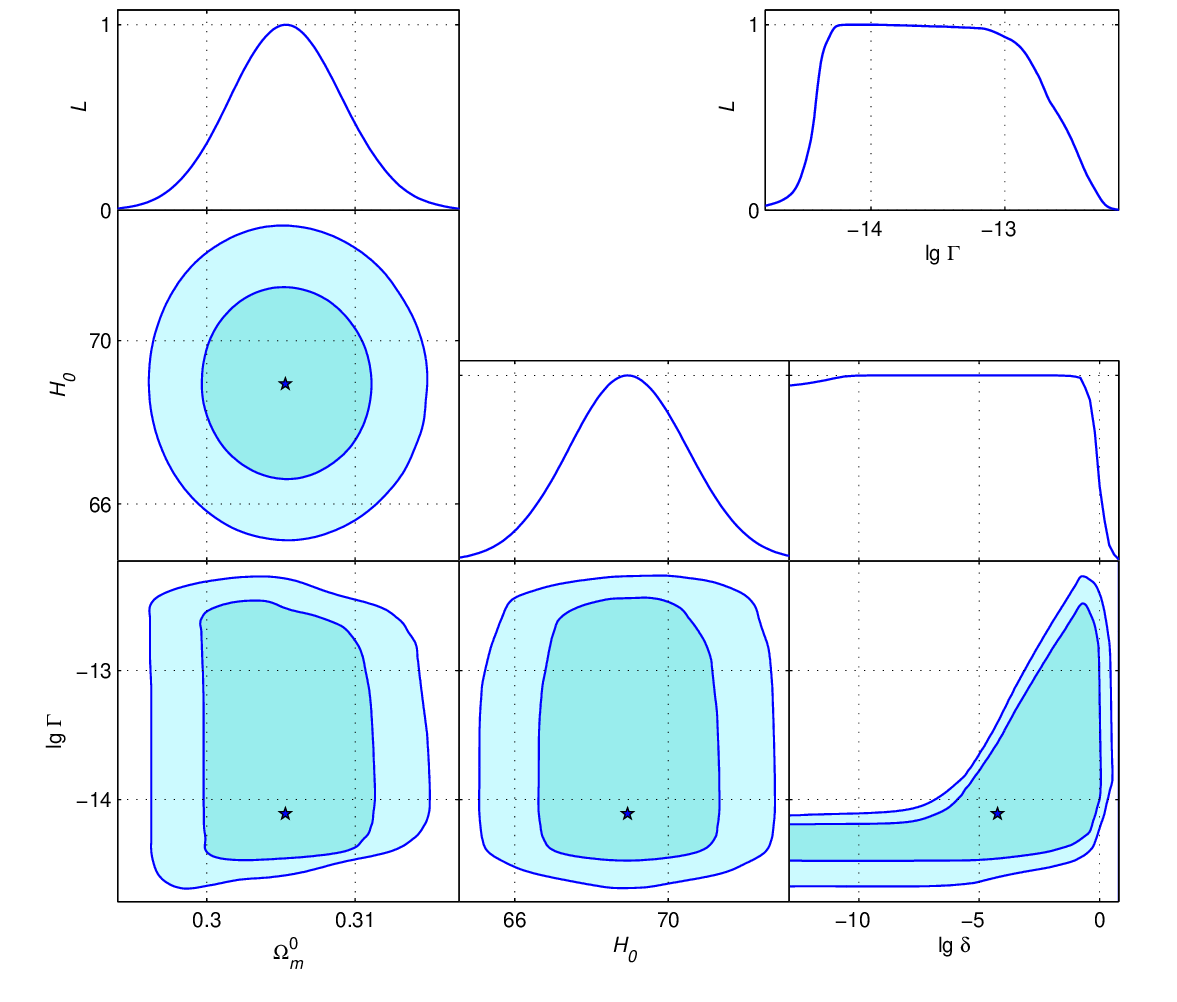}}
 \caption{For EGB model I $1\sigma$ and $2\sigma$ contour plots and likelihoods are depicted for model parameters
$\Omega_m^0$, $H_0$, $\delta$ and
$\Gamma=\tilde\lambda\delta/\varphi_0^2$. }
  \label{F4}
\end{figure}
As shown in Table~\ref{Estim}, the EGB scenarios have advantage in
$\min\chi^2$ over the $\Lambda$CDM model, but for a more
appropriate comparison between different models we should test
them with the Akaike information criterion (AIC) and the Bayesian
information criterion (BIC) \cite{Liddle_ABIC:2007}
 \begin{equation}
 \mbox{AIC} = \min\chi^2 +2N_p\,,\qquad \mathrm{BIC} = \min\chi^2 +N_p\cdot\log(N_d)
  \label{AICBIC}\end{equation}
Here $N_p$ is the number of free model parameters and (for BIC)
$N_d$ is the number of data points. In our calculations
$N_d=1744$, the number of model parameters $N_p=5$ for the EGB
models (\ref{xiV}), (\ref{6V}) and $N_p=2$ for the $\Lambda$CDM
scenario (\ref{HLCDM}). As shown in Table~\ref{Estim}, in AIC the
advantage of the EGB scenarios does not vanish, but they lose it
in BIC in favor of the $\Lambda$CDM model.
\begin{table}[hb]
\begin{center}
\caption{Minimum of $\chi^2$, AIC, BIC, the best fits from SNe Ia + BAO DESI + $H(z)$
(CC) + CMB data, $\Delta_{GW}^{(0.01)}$ for 6 EGB scenarios (\ref{6V}) and the
$\Lambda$CDM model (\ref{HLCDM}).}
\begin{tabular}{|l|c|c|c|c|c|c|c|}  \hline
 \hline  Model &   $\min\chi^2/d.o.f$& AIC & BIC & $\Omega_m^0$& $H_0$& $\Gamma\cdot10^{14}$ & $\Delta_{GW}^{(0.01)}$ \rule{0pt}{1.2em}   \\
\hline
 EGB I & 2035.05 /1741 & 2045.05&  2072.37& $0.3053^{+0.0038}_{-0.0037}$ & $68.94^{+1.57}_{-1.53}$  &
$0.776_{-0.385}^{+20.11}$& $4.67\cdot10^{-23}$ \rule{0pt}{1.2em}  \\ \hline
 EGB II & 2035.06 /1741 & 2045.06&  2072.38& $0.3053^{+0.0037}_{-0.0038}$ & $68.96^{+1.55}_{-1.56}$  &
$0.216_{-0.11}^{+9.72}$& $3.93\cdot10^{-24}$ \rule{0pt}{1.2em}  \\ \hline
 EGB III & 2035.05 /1741 & 2045.05&  2072.37& $0.3053^{+0.0037}_{-0.0036}$ & $69.02^{+1.47}_{-1.57}$  &
$0.218_{-0.104}^{+12.36}$& $1.83\cdot10^{-23}$ \rule{0pt}{1.2em}  \\ \hline
 EGB IV & 2035.06 /1741 & 2045.06&  2072.38& $0.3054^{+0.0037}_{-0.0039}$ & $68.98^{+1.54}_{-1.56}$  &
$0.865_{-0.42}^{+18.71}$& $1.05\cdot10^{-23}$ \rule{0pt}{1.2em}  \\ \hline
 EGB V & 2035.10 /1741 & 2045.10&  2072.42& $0.3052^{+0.0049}_{-0.0037}$ & $68.94^{+1.61}_{-1.56}$  &
$0.313_{-0.137}^{+14.08}$& $2.33\cdot10^{-23}$ \rule{0pt}{1.2em}  \\ \hline
 EGB VI & 2035.06 /1741 & 2045.06&  2072.38& $0.3052^{+0.0039}_{-0.0036}$ & $68.97^{+1.56}_{-1.57}$  &
$0.38_{-0.21}^{+11.63}$& $8.45\cdot10^{-24}$ \rule{0pt}{1.2em}  \\ \hline
$\Lambda$CDM& 2048.71 /1744 & 2052.71& 2063.64& $0.2923^{+0.0011}_{-0.0011}$& $67.62^{+1.52}_{-1.53}$ & - & -  \rule{0pt}{1.1em}  \\
\hline
  \hline \end{tabular}
 \end{center}
 \label{Estim}
\end{table}
One can see in Table~\ref{Estim}, that the best fits of the Hubble
constant $H_0$ for the EGB models (\ref{6V}) are larger than that
for the $\Lambda$CDM model, but this shift lies in 1$\sigma$ CL.
The 1$\sigma$ errors of $H_0$ are similar for all these models.
However, for $\Omega_m^0$ the estimations of errors in the EGB
case are more than 3 times larger than the $\Lambda$CDM
estimations, because of larger number $N_p=5$ of model parameters
for the EGB models. The best fits of $\Omega_m^0$ for EGB and
$\Lambda$CDM models, as was mentioned above, have more than
3$\sigma$ difference.

At the last column of Table~\ref{Estim} for the best fitted
solutions we estimate the GW speed deviation (\ref{DeltaGW})
 \begin{equation}
\Delta_\mathrm{GW}^{(0.01)}=\max\limits_{z\le0.01}|c_T^2-1|\,,
 \label{DeGW001}  \end{equation}
where the maximum is taken over the period $0\le z\le0.01$ related to the GW170817 event
\cite{LIGOScientific:2017vwq}. As one can see, all considered EGB models  satisfy the
GW170817 restriction (\ref{GW17}) \cite{LIGOScientific:2017vwq,Ezquiaga:2017ekz}
 $$
\Delta_\mathrm{GW}^{(0.01)}<6\cdot10^{-15}
 $$
with large advantage in magnitude. As was mentioned above, this
advantage can be enlarged, if we choose suitable values of
parameters $\tilde\lambda$,  $\delta$ and $\varphi_0$ keeping
almost the same $\min\chi^2$. It is possible, because the
deviation $\Delta_\mathrm{GW}$ and the value $\min\chi^2$
differently depend on $\tilde\lambda$, $\delta$ and $\varphi_0$.
When we estimate the remaining free model parameters
$\tilde\lambda$,  $\delta$ and $\varphi_0$, we should keep in mind
their mutual relations: as was mentioned above, the coupling
constant $\tilde\lambda$ enters into all dynamical equations only
with the factor $\delta$. This concerns not only equations
(\ref{eq12}), (\ref{eqphi2}) or, more evidently,
Eqs.~(\ref{eq11})\,--\,(\ref{eqphi6}), but also the equations
(\ref{psi0}) for $\psi|_{x=0}$ and Eqs.~(\ref{cGW17}) or
(\ref{cGW1716}) for $\Delta_{GW}$. The coupling constant
$\tilde\lambda$ enters into all mentioned  equations only with the
factor $\delta$ (however $\delta$ can act without
$\tilde\lambda$). This feature, connected with the inequality
(\ref{lambde}), becomes more clear, if we consider  in
Fig.~\ref{F3} contour plots of $\chi^2(\delta,\tilde\lambda)$ in
the $\delta-\tilde\lambda$ plane for the EGB model I. The wide
domain, where $\min\chi^2$ practically does not depend on
$\tilde\lambda$ and on $\delta$, can be seen for the two-parameter
distribution $\chi^2(\Omega_m^0,\tilde\lambda)$ and for the
likelihoods $\mathcal{L}(\tilde\lambda)$, $\mathcal{L}(\delta)$
where it looks like a horizontal plateau covering many orders of
magnitude. Due to this behavior we use the logarithmic scales with
$\lg\tilde\lambda\equiv\log_{10}\tilde\lambda$ and $\lg\delta$.
The above mentioned relation $\tilde\lambda\cdot\delta$ between
$\tilde\lambda$ and $\delta$ in dynamical equations, leads to the
plateau in Fig.~\ref{F3}:  it extends over more than 10 orders of
magnitude and limited at large $\delta$ ($\delta\simeq3$), because
$\delta$ acts independently in the potential $V(\varphi)$ and
equations (\ref{eq12}), (\ref{eqphi2}). In Fig.~\ref{F3} one can
see another limit: the mentioned plateau does not extend to small
values of $\tilde\lambda$. However small values
$\tilde\lambda<10^{-9}$ are not forbidden, for these
$\tilde\lambda$ the EGB model becomes too close to the
$\Lambda$CDM model in its late-time evolution and yields
$\min\chi^2$ of order 2048 beyond the $2\sigma$ CL. A similar
behavior also occurs below the left-bottom border of the plateau
domain at $\tilde\lambda\cdot\delta<10^{-12}$.

To exclude the described effect of plateau or degeneracy for taken
separately parameters $\tilde\lambda$ and $\delta$, we should
consider their product,
 \begin{equation}
\Xi=\tilde\lambda\cdot\delta
 \label{lmde}  \end{equation}
as a new free model parameter. However, these tests and attempts to calculate the best
fitted value led to a similar plateau for $\Theta$. During the late-time epoch at
$z<1000$, where we work with $\Lambda$CDM-like solutions of the EGB models (\ref{6V})
under the conditions  (\ref{psi01}), (\ref{psi00}), the scalar field $\varphi$ is close
to the constant (its initial value): $\varphi\simeq\varphi_0$. Hence, the product
$\tilde\lambda\cdot\delta$ appears to be related with $\varphi_0$ in dynamical equations
(\ref{eq12}), (\ref{eqphi2}), (\ref{eq11})\,--\,(\ref{eqphi6}) during late times. To
take into account this relation, we introduce a new  parameter as the combination
 \begin{equation}
\Gamma=\frac{\tilde\lambda\cdot\delta}{\varphi_0^m},\qquad
 m=\left\{\begin{array}{ll} 2, & \mbox{ for models I, III, IV, V},\\
      3, & \mbox{ for models II, VI}\rule{0pt}{1.3em}.
 \end{array} \right.
 \label{lmdeph0}  \end{equation}
The results of the analysis with this parameter are tabulated in
Table~\ref{Estim} and shown in Fig.~\ref{F4} for the EGB model I.
The contour plots and the likelihood $\mathcal{L}(\Gamma)$  in
Fig.~\ref{F4} show that the ``plateau'' effect is partially
suppressed for the parameter
$\Gamma=\tilde\lambda\delta/\varphi_0^2$. Due to this reason the
best fits in Table~\ref{Estim} can be determined for $\Gamma$, but
they appear to be too widened for $\tilde\lambda$, $\delta$,
$\varphi_0$ separately. The other EGB models (\ref{6V}) depend on
these parameters similarly. The contour plots in  $\Gamma-H_0$ and
$\Gamma-\delta$ planes in Fig.~\ref{F4} behave in accordance with
the above mentioned features of these parameters. In particular,
for $\delta$ we see the plateau, covering many orders of
magnitude. Note that low values of the parameter  $\Gamma$ lying
below $2\sigma$ CL contours  in Fig.~\ref{F4}  are not forbidden:
the EGB scenarios just appear less successful at these values
because of too close similarity with the $\Lambda$CDM model during
the late-time epoch.

\section{Conclusions}
\label{Con}

In this paper,  EGB gravity scenarios with the coupling factor
$\xi=-\lambda/{V(\phi)}$ and 6 variants of the potential
(\ref{6V}) have been investigated in their late-time dynamics and
tested with observational data. These models are compatible with
the GW170817 event, can be compatible with either of the Planck
and ACT data and also produce adiabatic inflationary
perturbations. The EGB coupling function $\xi(\phi)$ is not
constrained by the equation $\ddot\xi=H\dot\xi$
\cite{Odintsov:2020sqy,Odintsov:2020zkl,Odintsov:2020xji,Oikonomou:2020oil,OdintsovOF:2021},
but the EGB models should satisfy the restriction on the GW speed
(\ref{GW17}) coming from the GW170817 event
\cite{LIGOScientific:2017vwq,Ezquiaga:2017ekz}.

All the considered EGB scenarios can satisfy the restriction
(\ref{GW17}) and fit the observational data, if we extract and use
their solutions with the scalar field behaving closely to a
constant $\varphi\simeq\varphi_0$ in its late-time evolution.
These solutions should satisfy the conditions (\ref{psi01}),
(\ref{psi00}). In this case the potential $V(\varphi))$ is also
close to a constant that leads to $\Lambda$CDM-like late-time
behavior of the  EGB models. Only under the conditions
(\ref{psi01}), (\ref{psi00}) these models can satisfy at late
times the GW speed restriction (\ref{GW17}) and fit the
observational datasets, including the Pantheon+ SNe Ia
data\cite{PantheonP:2022}, DESI DR2 BAO data \cite{DESI:2025zgx},
the Hubble parameter measurements $H(z)$  (CC) and CMB data
\cite{Planck2018}. The results of these tests summarized in
Table~\ref{Estim} and in Fig.~\ref{F2} are very close for all 6
EGB scenarios (\ref{6V}), they are more successful in comparison
to the $\Lambda$CDM model not only in $\min\chi^2$ but also in
Akaike (AIC) information criterion (\ref{AICBIC}). However, in
Bayesian information criterion (BIC) \cite{Liddle_ABIC:2007} the
EGB scenarios (\ref{6V}) lose their advantage.

When we test the EGB models (\ref{6V}) varying their model
parameters $\tilde\lambda$, $\delta$ and $\varphi_0$, we observe
the  plateau as shown, in particular, in Fig.~\ref{F3}. Inside
this  plateau, covering many orders of magnitude for these
parameters, the minimum of $\chi^2$ function (\ref{chitot})
remains practically constant. This effect is the consequence of
mutual relations between the mentioned parameters, they enter into
critical terms of all dynamical equations as the combination
$\tilde\lambda\delta/\varphi^m$ at $\varphi\gg\delta$. For the
explored $\Lambda$CDM-like solutions with $\varphi\simeq\varphi_0$
this combination is reduced to the constant $\Gamma$
(\ref{lmdeph0}) that determines evolution and leads to the
mentioned  plateau for 3 parameters taken separately.

Viable $\Lambda$CDM-like solutions of the EGB models (\ref{6V})
behave as shown in Fig.~\ref{F1}: they deviate in from a
$\Lambda$CDM behavior only at redshifts $z>1000$. Their success in
$\min\chi^2$ and AIC in comparison to the $\Lambda$CDM model is
explained by this early-time difference of $H(z)$ leading to
better fits for CMB data (\ref{parCMB}) and BAO data
(\ref{parBAO}) related with  the comoving sound horizon $r_d$ at
the end of the baryon drag era. We can treat this difference in
$H(z)$ as a varying early dark energy, but a late-time (at
$z<100$) varying dark energy is not supported by the EGB scenarios
(\ref{6V}). This is the reason of their moderate success in
$\min\chi^2$ and BIC in comparison to the $w_0w_1CDM$ and $F(R)$
models
\cite{OdintsovSGS_game:2024,Odintsov:2025jfq,Odintsov:2026fyc,Odintsov:2026mjb}
with the effective varying dark energy. The EGB scenarios
(\ref{6V}) also may describe a late-time varying dark energy, but
these solutions are not viable because of singularities, the GW
speed restriction (\ref{GW17}) or observational data fits.

\begin{acknowledgments}
S.D. Odintsov acknowledges support from the Arrakihs mission
through grant number PID2025-168567OB-C62 of the Spanish
Ministerio de Ciencia, Innovaci\'{o}n y Universidades. GS
acknowledges support from the Russian Science Foundation through
grant 26-22-00472.
\end{acknowledgments}

\end{document}